\documentclass[a4paper, 10pt, twocolumn]{article}
\usepackage[british]{babel}
\usepackage{microtype}
\usepackage{amsmath,amsfonts,amsthm}
\usepackage[svgnames,table]{xcolor}
\definecolor{GammaDarkGreen}{rgb}{0.113,0.278,0.2745}
\definecolor{GammaCharcoal}{rgb}{0.0706, 0.0706, 0.0706}
\definecolor{GammaRed}{HTML}{B71325}
\definecolor{GammaGreen}{HTML}{004846}
\usepackage{booktabs}
\usepackage{lastpage}
\usepackage{graphicx}
\usepackage{enumitem}
\setlist{leftmargin=*,itemsep=0.4ex,parsep=0ex,topsep=0.8ex,partopsep=0ex}
\setlist[itemize]{label=\color{GammaRed}$\triangleright$}
\usepackage{sectsty}
\chapterfont{\normalfont\Large\color{GammaRed}}
\sectionfont{\normalfont\Large\color{GammaRed}}
\subsectionfont{\normalfont\large\color{GammaCharcoal}}
\subsubsectionfont{\normalfont\normalsize\color{GammaGreen}}

\usepackage{subfig}

\usepackage{caption}
\DeclareCaptionLabelFormat{abbrevfig}{\color{GammaRed}Fig.\ #2}
\DeclareCaptionLabelFormat{abbrevtab}{\color{GammaRed}Tab.\ #2}
\usepackage[pdftex]{hyperref}
\pdftrailerid{}
\hypersetup{colorlinks=true,linkcolor=GammaDarkGreen,citecolor=GammaDarkGreen,filecolor=GammaDarkGreen,urlcolor=GammaDarkGreen}

\addto\extrasenglish{%
}

\usepackage{geometry}
\usepackage[utf8]{inputenc}
\usepackage[T1]{fontenc}
\IfFileExists{nimbusmononarrow.sty}{\usepackage{nimbusmononarrow}}{}
\usepackage{tgheros}
\usepackage{sansmath}
\usepackage{fancyhdr}
\usepackage{titling}

\newcommand{\authorstyle}[1]{{\large\color{GammaCharcoal}#1}}
\newcommand{\institution}[1]{{\footnotesize\itshape\color{GammaDarkGreen}#1\/}}
\newcommand{\onbehalf}[1]{{\large\color{GammaCharcoal}#1}}

\pretitle{%
    \noindent
    \begin{minipage}[t]{0.63\textwidth}\vspace{20pt}
        \LARGE\color{GammaRed}
}

\posttitle{%
    \end{minipage}%
    \hfill
    \begin{minipage}[t]{0.33\textwidth}\vspace{-50pt}
        \raggedleft
        \includegraphics[width=\linewidth]{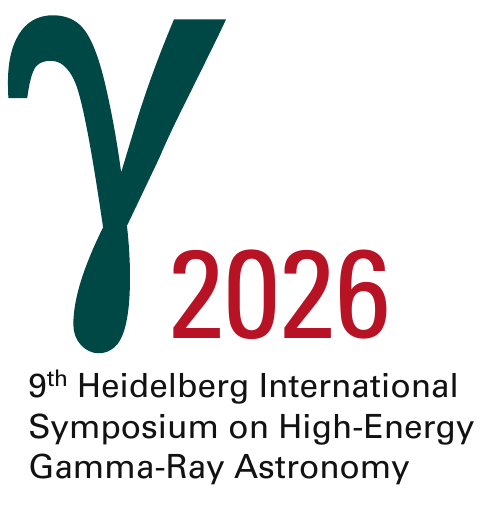}
    \end{minipage}%
}

\preauthor{\color{GammaDarkGreen}}
\postauthor{}
\predate{\begin{flushleft}\large\color{GammaRed}}
\postdate{\par\end{flushleft}}

\usepackage{lettrine}
\usepackage{xstring}
\newcommand{\initial}[1]{\lettrine[lines=2,findent=4pt,nindent=0pt]{\color{GammaRed}\emph{#1}}{}}
\newcommand{\lettrineabstract}[1]{\StrLeft{#1}{1}[\firstletter]\initial{\firstletter}\emph{{\StrGobbleLeft{#1}{1}}}}

\usepackage[backend=bibtex,style=numeric-comp,sorting=none,giveninits=true,citestyle=numeric]{biblatex}
\usepackage[autostyle=true]{csquotes}

\title{
    Deep learning detection of gamma-ray sources in Fermi-LAT data
}

\author{
	\authorstyle{G.~Principe\textcolor{GammaDarkGreen}{\textsuperscript{1,2,3}}, S.~Bhattacharyya\textcolor{GammaDarkGreen}{\textsuperscript{4}}, D.~Malyshev\textcolor{GammaDarkGreen}{\textsuperscript{5}}, G.~Zaharijas\textcolor{GammaDarkGreen}{\textsuperscript{4}} \onbehalf{on behalf of the \textit{Fermi}-LAT Collaboration}}
	\newline\newline
    {\footnotesize
        \textsuperscript{\color{GammaDarkGreen}1}\institution{Dipartimento di Fisica, Universit\`a di Trieste, I-34127 Trieste, Italy}\\
        \textsuperscript{\color{GammaDarkGreen}2}\institution{Istituto Nazionale di Fisica Nucleare, Sezione di Trieste, I-34127 Trieste, Italy}\\
        \textsuperscript{\color{GammaDarkGreen}3}\institution{INAF -- Istituto di Radioastronomia, I-40129 Bologna, Italy}\\
        \textsuperscript{\color{GammaDarkGreen}4}\institution{University of Nova Gorica, Centre for Astrophysics and Cosmology, Vipavska 11c, Ajdov\v{s}\v{c}ina, Slovenia}\\
        \textsuperscript{\color{GammaDarkGreen}5}\institution{Erlangen Centre for Astroparticle Physics, Nikolaus-Fiebiger-Str. 2, 91058, Erlangen, Germany}
    }\\
}

\date{\today}
\newcommand{\website}{\href{https://plan.events.mpg.de/event/543/}{Proceedings of the 9th Heidelberg Gamma-Ray Symposium}}

\newcommand{\FermiLAT}{\textit{Fermi}-LAT}

\begin{document}
\sansmath\maketitle
\thispagestyle{fancy}

\lettrineabstract{We present a novel end-to-end deep-learning framework for gamma-ray source detection and characterization that addresses key limitations of traditional
likelihood-based analyses, which are strongly affected by large and uncertain diffuse gamma-ray backgrounds, particularly near the Galactic plane. Our approach replaces
explicit background modeling with a data-driven strategy, combining a U-Net-based segmentation network with dedicated deep neural networks for source localization, flux
estimation, and probabilistic validation. Trained on realistic simulations of ten years of Fermi-LAT observations, the method demonstrates robust performance across different
interstellar emission models, achieving completeness and precision comparable to established likelihood-based catalogs. This work establishes a scalable and model-independent
framework, paving the way for next-generation applications of deep learning in gamma-ray source detection and characterization.}

\section{Introduction}
\label{sec:intro}

Since its launch in 2008, the Large Area Telescope (LAT) on board the \textit{Fermi} Gamma-ray Space Telescope~\cite{Atwood2009} has surveyed the whole sky between 20~MeV and more than 300~GeV. The general LAT catalogs, such as 4FGL and its incremental releases~\cite{Abdollahi2020,Ballet2020}, now contain several thousand sources. They are built with maximum-likelihood estimation (MLE): candidate sources are first identified in residual maps and then fitted together with a model of the diffuse emission in many regions of interest.

The reliability of this approach depends on how well the assumed models describe the data. The most critical ingredient is the Galactic interstellar emission model (IEM)~\cite{Strong2000,Strong2007,Vladimirov2011,Acero2016}, which dominates the gamma-ray sky at GeV energies. Defects of the IEM can create spurious sources or hide real ones, especially along the Galactic plane, where the diffuse emission is brightest and most structured.

Deep neural networks (DNNs), which can learn complex non-linear representations directly from data, have transformed many fields of science and engineering. Because they do not need an explicit background model, they may also be intrinsically more robust against mismodelling of the diffuse emission. Their application to gamma-ray source detection, however, is still at an early stage~\cite{Drozdova2020,Panes2021,Eckner2025}. Methods that do not rely on a likelihood model have already proved useful for LAT catalogs: the first LAT catalog of sources below 100~MeV (1FLE) was built with a wavelet-based detection algorithm~\cite{Principe2018}.

Building on the AutoSourceID approach~\cite{Panes2021,Stoppa2022}, we have developed the first fully end-to-end deep-learning pipeline that detects, localises and characterises gamma-ray sources directly from full-sky LAT photon data. In this contribution we describe the pipeline and its performance on simulations. Its application to real data, the first deep-learning all-sky list of LAT sources (1FDL), is presented in~\cite{Bhattacharyya2026}.

\section{Data and simulations}
\label{sec:data}

We use 10 years of LAT data collected between 4 August 2008 and 5 August 2018, the same time interval as the 4FGL-DR2 catalog~\cite{Ballet2020}. Photons are selected between 300~MeV and 1~TeV. We use only events converting in the front section of the tracker (FRONT), which have a better angular resolution than those converting in the back section (BACK). The data are divided into six energy bins (Table~\ref{tab:ebins}) with a pixel size that decreases with energy, following the improving angular resolution.

The pipeline is trained on realistic all-sky simulations produced with the Fermitools. They include the energy-dependent instrument response and the properties of the main source classes in 4FGL-DR2 (spectral shapes, flux and spatial distributions). For the diffuse background we used the IEMs adopted for the 4FGL and 3FGL catalogs (\texttt{gll\_iem\_v07} and \texttt{gll\_iem\_v06}, respectively). The model trained with the more recent IEM is our benchmark. The second IEM is used to test how robust the pipeline is against a change of the diffuse model.

\begin{table}
    \centering
    \begin{tabular}{|p{2.6cm}|p{3.2cm}|}
        \hline
        \rowcolor{lightgray}
        \textbf{Energy bin [GeV]} & \textbf{Pixels per patch side} \\
        \hline \hline
        0.3--0.5   & 32  \\ \hline
        0.5--1     & 32  \\ \hline
        1--2       & 64  \\ \hline
        2--7       & 128 \\ \hline
        7--20      & 256 \\ \hline
        20--1000   & 256 \\
        \hline
    \end{tabular}
    \caption{Energy bins used as input channels of the detection network, with the number of pixels per side of the $\sim10^\circ\times10^\circ$ input patches. All channels are resampled to a common $128\times128$ grid before entering the network~\cite{Bhattacharyya2026}.}
    \label{tab:ebins}
\end{table}

\section{The deep-learning pipeline}
\label{sec:pipeline}

\begin{figure*}
    \centering
    \includegraphics[width=0.8\textwidth]{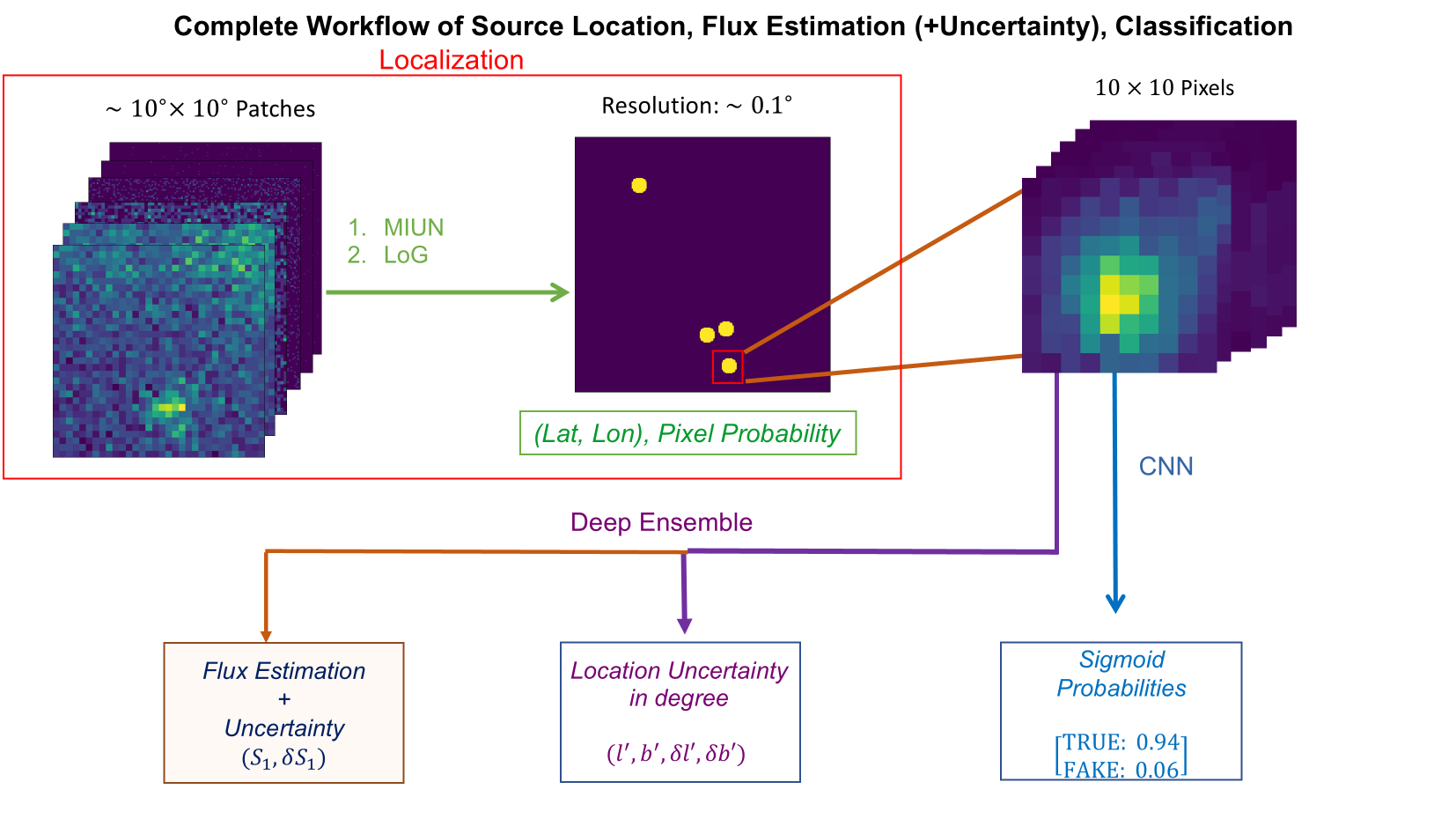}
    \caption{Workflow of the pipeline. Sources are detected and localised in $\sim10^\circ\times10^\circ$ patches through segmentation with the multi-input U-Net (MIUN) followed by a Laplacian-of-Gaussian (LoG) blob finder. Smaller cutouts of $20\times20$ pixels, centred on each candidate, are then passed to deep ensembles that estimate the flux above 1~GeV and the localisation uncertainty, and to a CNN classifier that returns the probability for the candidate to be a genuine source. Taken from \cite{Bhattacharyya2026}.}
    \label{fig:workflow}
\end{figure*}

The pipeline consists of two main modules (Fig.~\ref{fig:workflow}): a detection and localisation module, which produces a list of source candidates with their sky coordinates, and a characterisation module, which estimates the properties of each candidate.

\subsection{Detection and localisation}
\label{sec:detection}

\begin{figure*}
    \centering    \includegraphics[width=0.8\textwidth]{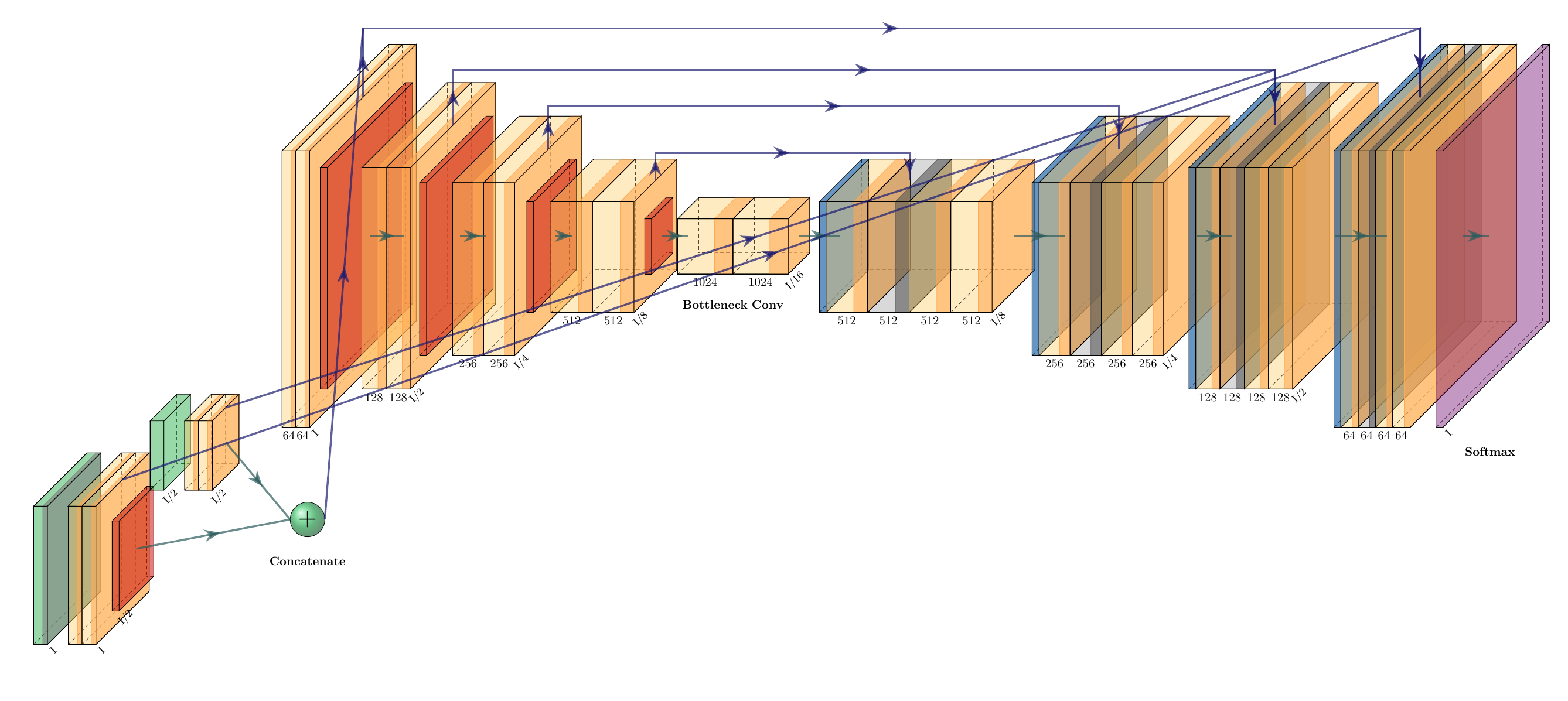}
    \caption{Schematic representation of the multi-input U-Net (MIUN) architecture. The energy-binned count maps (left) are processed by separate input branches and concatenated before the encoder--decoder structure, which returns a segmentation map of source probabilities (right). Adapted from \cite{Bhattacharyya2026}.}
    \label{fig:miun}
\end{figure*}

Since the number of sources in a sky patch is not known a priori, we treat detection as a semantic segmentation problem, in which each pixel is classified as belonging either to a source or to the diffuse background. For this task we use a network based on the U-Net~\cite{Ronneberger2015}, a convolutional encoder--decoder architecture in which skip connections between the encoding and decoding paths preserve the small-scale spatial information needed for accurate localisation. To process simultaneously the six energy bins, whose maps have different sizes to follow the energy dependence of the LAT angular resolution, we extended it into a multi-input U-Net (MIUN, Fig.~\ref{fig:miun}): features are first extracted separately from each input and then combined in a common U-Net, which returns a single segmentation map. Lower-energy bins carry more photons but poorer positional information; the output map therefore adopts the $\sim0.1^\circ$ pixel size of the 2--7~GeV bin, while the network still uses the lower-energy data to detect faint or soft sources with few photons above a few GeV.

The training targets are masks with disks of fixed radius around the simulated source positions, with the radius optimised as a hyperparameter. The network is trained with a binary cross-entropy loss, and its output scores are converted into binary source maps with a threshold of 0.4, chosen by maximising the Dice coefficient between predicted and true masks. The centres of the source candidates are then found with a Laplacian-of-Gaussian (LoG) blob detector~\cite{Stoppa2022}, with a characteristic width of $\sim0.6^\circ$ set by the size of the training masks. The LoG filter, also known as the Mexican-hat wavelet, has a long history in LAT analyses: it is the basis of the PGWave algorithm~\cite{Damiani1997}, used for the 1FGL~\cite{Abdo2010}, 2FGL~\cite{Nolan2012} and 1FLE~\cite{Principe2018} catalogs. Compared with the K-means clustering adopted in our previous work~\cite{Panes2021}, it works through convolution-like filtering rather than pixel-by-pixel clustering, which substantially speeds up the processing of the segmentation maps. Candidates detected in overlapping patches, or closer than $0.1^\circ$ to each other, are finally merged, keeping only the brightest one.

\subsection{Characterisation}
\label{sec:characterisation}

For each candidate, a cutout of $20\times20$ pixels ($\sim2^\circ\times2^\circ$) centred on the predicted position is extracted in every energy bin and passed to three dedicated sub-modules. All networks are trained with flips and $90^\circ$ rotations as data augmentation, early stopping and a learning rate reduced on plateau.
\begin{itemize}[label=\color{GammaRed}\Large\textbullet]
    \item \textbf{Flux estimation.} A deep ensemble~\cite{Lakshminarayanan2017} of ten convolutional neural networks (CNN) using visual-geometry-group methodology~\cite{Simonyan2015} predicts the photon flux above 1~GeV, $S_1$, together with its uncertainty, using a negative log-likelihood (NLL) loss. To cope with the wide dynamic range of the fluxes ($\sim10^{-12}$--$10^{-6}$~ph~cm$^{-2}$~s$^{-1}$), the networks are trained on standardised values of $\log S_1$, and bright sources ($S_1>10^{-8}$~ph~cm$^{-2}$~s$^{-1}$) are over-represented by 50\% in the training set. The predicted fluxes show a smaller scatter at high latitude, and spurious candidates are systematically assigned lower fluxes than genuine ones.
    \item \textbf{True--spurious classification.} Because the detection step is tuned for high recall, $\sim$18--19\% of the candidates in the simulations are spurious. A CNN classifier with a sigmoid output, trained with a binary cross-entropy loss, assigns each candidate a probability of being a genuine source. Owing to the class imbalance, the standard threshold of 0.5 retains $\sim$94\% of the genuine sources but accepts $\sim$18\% of the spurious ones. Maximising Youden's index ($J=\mathrm{TPR}-\mathrm{FPR}$) gives an optimal threshold that retains $\sim$89\% of the genuine sources while lowering the false-positive rate to $\sim$7\%.
    \item \textbf{Location refinement.} A second deep ensemble of ten networks takes as input both the cutouts and the LoG coordinates; the mean of the ensemble gives the refined position and its spread the positional uncertainty. The refined positions are more accurate than the LoG ones, especially for $S_1 > 3\times10^{-10}$~ph~cm$^{-2}$~s$^{-1}$, where most sources are detected, and more than 97\% of the genuine sources are localised within $0.2^\circ$ of their true position.
\end{itemize}

\section{Performance}
\label{sec:performance}

\begin{figure*}
    \centering
    \includegraphics[width=0.95\columnwidth]{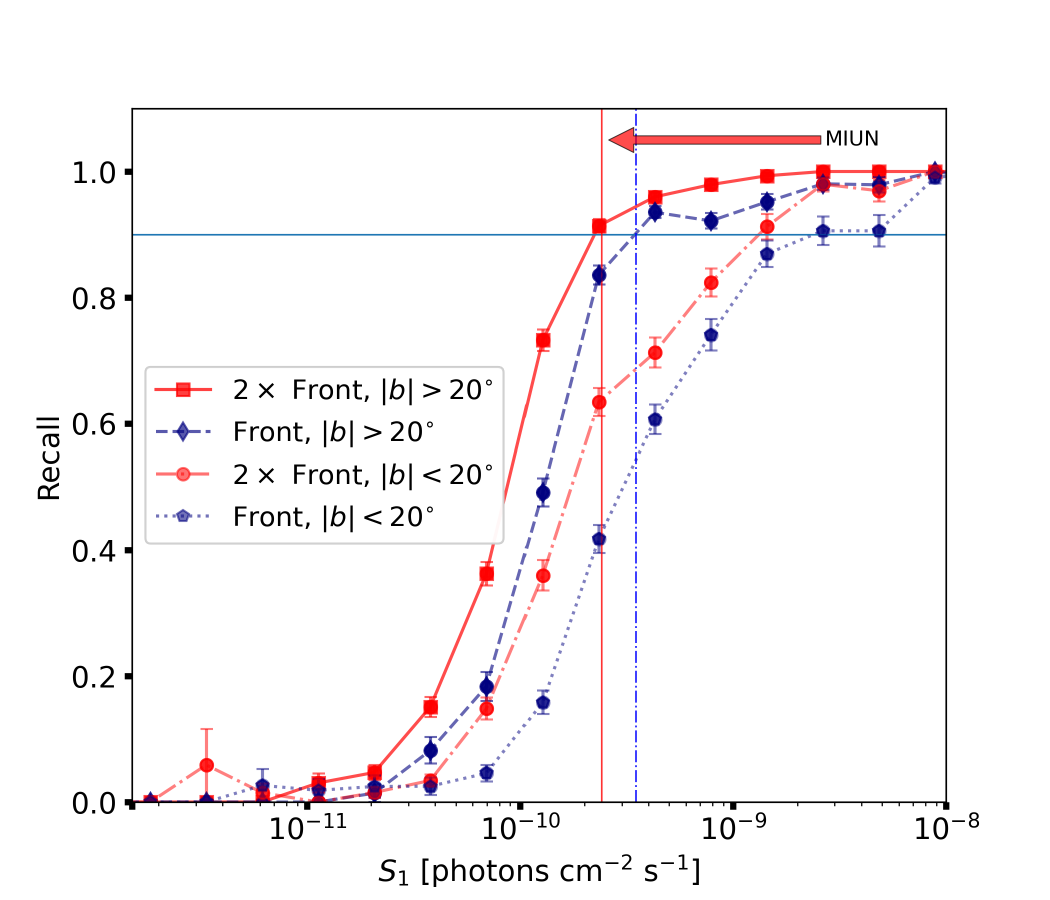}
    \caption{Recall (completeness) as a function of the photon flux above 1~GeV, $S_1$, for high-latitude ($|b|>20^\circ$) and low-latitude ($|b|<20^\circ$) sources, using FRONT events only (blue) and doubled FRONT statistics (red). The horizontal line marks a recall of 90\%. Vertical lines indicate the corresponding MIUN sensitivities. Taken from \cite{Bhattacharyya2026}.}
    \label{fig:recall}
\end{figure*}

We measure the performance of the pipeline on independent simulations in terms of recall (the fraction of simulated sources that are recovered) and precision (the fraction of detected sources that are genuine). Figure~\ref{fig:recall} shows the recall as a function of $S_1$ for high- and low-latitude sources. To estimate how the performance improves with more statistics, we show it both for the FRONT events alone and for simulations with doubled FRONT statistics.

We define the sensitivity of the method conservatively, as the flux at which the recall reaches 90\%. At high latitude ($|b|>20^\circ$) it is $S_1\simeq3.6\times10^{-10}$~ph~cm$^{-2}$~s$^{-1}$ with FRONT events only, and $S_1\simeq2.3\times10^{-10}$~ph~cm$^{-2}$~s$^{-1}$ with doubled FRONT statistics~\cite{Bhattacharyya2026}. For comparison, the 4FGL sensitivity of $\sim2\times10^{-12}$~erg~cm$^{-2}$~s$^{-1}$ above 100~MeV~\cite{Abdollahi2020} corresponds to a photon flux of $S_1 \sim 1.6 \times 10^{-10}\,\text{ph}\,\text{cm}^{-2}\,\text{s}^{-1}$ above 1~GeV, assuming a power-law spectrum with photon index $\Gamma = 2.3$, close to the median spectral index in 4FGL. The two values are not strictly equivalent: our sensitivity is based on the completeness of source recovery, whereas the 4FGL one is inferred from the flux at the peak of the source-count distribution. 
Moreover, our analysis uses only FRONT events. Because BACK-converted events have a poorer angular resolution than FRONT-converted ones, a combined FRONT+BACK analysis is expected to perform between the FRONT-only and doubled-FRONT cases shown in Fig.~\ref{fig:recall}. The sensitivity obtained with doubled FRONT statistics should therefore be regarded as a lower limit on the flux threshold achievable with the full data set.
At low latitude the performance degrades, as expected given the brighter and more structured diffuse emission.

To test the robustness against IEM mismodelling, we compared the source lists obtained with the two diffuse models. The resulting differences in effective precision and recall are comparable to, or smaller than, those between the likelihood-based 4FGL catalog and its preliminary version FL8Y, which were built with different IEMs~\cite{Bhattacharyya2026}.



\section{Conclusions}
\label{sec:conclusions}

We have presented the first fully end-to-end deep-learning method for gamma-ray source detection in LAT data. The main results are:
\begin{enumerate}[label=\color{GammaRed}\large\theenumi]
    \item A fully supervised deep-learning pipeline can produce a list of gamma-ray sources with their positions, fluxes and reliability, directly from full-sky photon data and without relying on traditional likelihood methods.
    \item Its performance, in terms of precision and recall, is comparable to that of the standard likelihood-based method, and it is robust against changes of the interstellar emission model.
\end{enumerate}
Deep learning therefore offers a complementary approach to likelihood-based analyses. It scales well to large data volumes and complex backgrounds, making it promising for future \FermiLAT\ catalogs and for the next generation of gamma-ray instruments.

\section*{Acknowledgements}
The \FermiLAT\ Collaboration acknowledges support for LAT development, operation and data analysis from NASA and DOE (United States), CEA/Irfu and IN2P3/CNRS (France), ASI and INFN (Italy), MEXT, KEK and JAXA (Japan), and the K.A.~Wallenberg Foundation, the Swedish Research Council and the National Space Board (Sweden). Science analysis support in the operations phase from INAF (Italy) and CNES (France) is also gratefully acknowledged. This work was performed in part under DOE Contract DE-AC02-76SF00515. G.P acknowledges ISCRA for awarding this project access to the LEONARDO supercomputer, owned by the EuroHPC Joint Undertaking, hosted by CINECA (Italy).

\printbibliography[title={References}]

\end{document}